\documentclass[10pt,a4paper]{article}
\usepackage[a4paper,textwidth=181mm,top=13mm,bottom=12.8mm,footskip=7.5mm]{geometry}
\usepackage{fontspec,amsmath,unicode-math,graphicx,booktabs,multicol,caption}
\usepackage[numbers,square,sort&compress]{natbib}
\setcitestyle{numbers,square,comma}
\usepackage[english]{babel}
\addto\captionsenglish{}
\usepackage[hidelinks,unicode]{hyperref}

\newcommand{\Ups}{\Upsilon(1\mathrm{S})}
\newcommand{\ud}{\mathrm d}
\newcommand{\GeV}{\,\mathrm{GeV}}\newcommand{\gs}{\,\mathrm{GeV}^{2}}
\newcommand{\gi}{\,\mathrm{GeV}^{-2}}\newcommand{\fm}{\,\mathrm{fm}}
\newcommand{\bodytype}{\fontsize{9.6}{11.2}\selectfont}
\AtBeginDocument{\renewcommand{\normalsize}{\bodytype}\normalsize
\lefthyphenmin=2\relax\righthyphenmin=3\relax
\setlength{\abovedisplayskip}{5pt plus 1pt minus 1pt}
\setlength{\belowdisplayskip}{5pt plus 1pt minus 1pt}
\setlength{\abovedisplayshortskip}{2pt plus 1pt}
\setlength{\belowdisplayshortskip}{4pt plus 1pt}}
\DeclareCaptionFont{platefont}{\fontsize{9.1}{10.55}\selectfont}
\RequirePackage{needspace}
\makeatletter
\renewcommand{\bibsection}{%
  \par\needspace{5\baselineskip}%
  \addvspace{5pt}\noindent\textbf{\refname}\par
  \nobreak\vskip 2pt\relax\@afterheading}
\makeatother
\newcommand{\papertitle}{Gluon gravitational form factors of the proton in exclusive \(\Upsilon(1\mathrm{S})\) photoproduction}
\providecommand{\paperauthors}{}\providecommand{\paperaffiliations}{}\providecommand{\correspondence}{}
\newcommand{\affiliationline}[2]{%
  \begingroup\hangindent=1em\hangafter=1\noindent
  \makebox[1em][l]{\textsuperscript{#1}}#2\par\endgroup}
\renewcommand{\paperauthors}{\mbox{Xiao-Yun Wang\textsuperscript{1,2,*}} and \mbox{Yu-Song Chen\textsuperscript{1}}}
\renewcommand{\paperaffiliations}{%
\affiliationline{1}{Department of Physics, Lanzhou University of Technology, Lanzhou 730050, China}
\affiliationline{2}{Lanzhou Center for Theoretical Physics, Key Laboratory of Theoretical Physics of Gansu Province, Lanzhou University, Lanzhou, Gansu 730000, China}}
\renewcommand{\correspondence}{\textsuperscript{*}\,Corresponding author. Email:\,\href{mailto:xywang@lut.edu.cn}{xywang@lut.edu.cn}}
\newcommand{\startletter}{%
\begingroup\setlength{\parindent}{0pt}%
{\raggedright\fontsize{18}{21}\selectfont\bfseries\papertitle\par}
\vspace{4pt}{\fontsize{11}{14}\selectfont\paperauthors\par}
\ifx\paperaffiliations\empty\else\vspace{2pt}{\raggedright\fontsize{8.8}{10.5}\selectfont\paperaffiliations\par}\fi
\ifx\correspondence\empty\else\vspace{2.5pt}{\fontsize{8.8}{10.5}\selectfont\correspondence\par}\fi
\vspace{5pt}{\bfseries Abstract\par}\nobreak\vspace{1.5pt}%
\paperAbstract\par\vspace{4pt}
\textbf{Keywords}\quad bottomonium photoproduction, gluon gravitational form factors, proton structure\par
\textbf{PACS}\quad 13.60.Le, 14.20.Dh, 14.40.Pq\par\endgroup\vspace{5pt}}

\newcommand{\plate}[4][0.955]{\begin{figure}[!tbp]\centering
\includegraphics[width=#1\linewidth]{#2.eps}\caption{#4}\label{fig:#3}\end{figure}}
\newcommand{\wideplate}[3]{\begin{figure*}[!t]\centering
\includegraphics[width=0.77\textwidth]{#1.eps}\caption{#3}\label{fig:#2}\end{figure*}}
\newcommand{\figTotal}{\plate{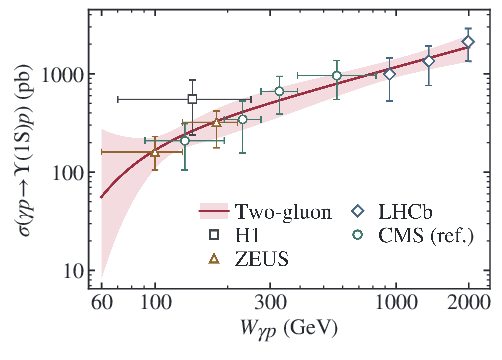}{total}{Total cross section for exclusive \(\gamma p\to\Ups p\) photoproduction. The band spans fits with \(\Delta Q=Q-Q_{\min}\leq1\) at fixed \(\kappa\). CMS points are shown for comparison only.}}
\newcommand{\figSlope}{\plate{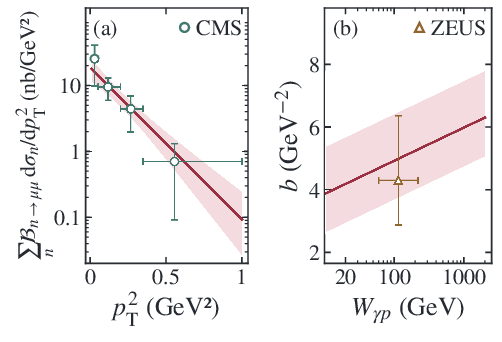}{constraints}{(a) CMS unresolved dimuon \(p_{\mathrm T}^2\) spectrum for the three \(\Upsilon\) states in ultraperipheral \(p\)Pb collisions, with horizontal bars spanning the bins. (b) ZEUS diffraction slope for \(\Ups\) over \(60<W<220\GeV\).}}
\newcommand{\figSkew}{\plate{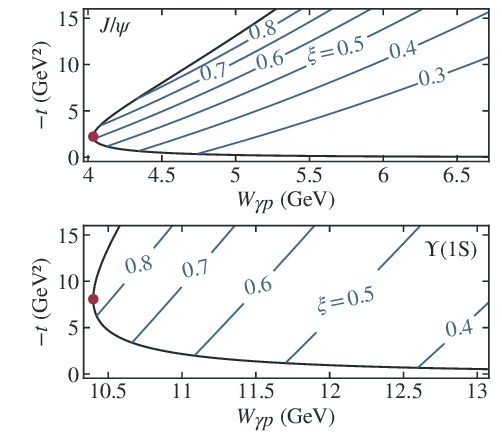}{skew}{Physical kinematic boundaries and contours of constant skewness \(\xi\) over the same range of excess energy for both mesons. Dots mark the respective thresholds. For \(\Ups\), the \(\xi=0.4\) contour enters the physical region just above the matching window.}}
\newcommand{\figForward}{\plate[0.942]{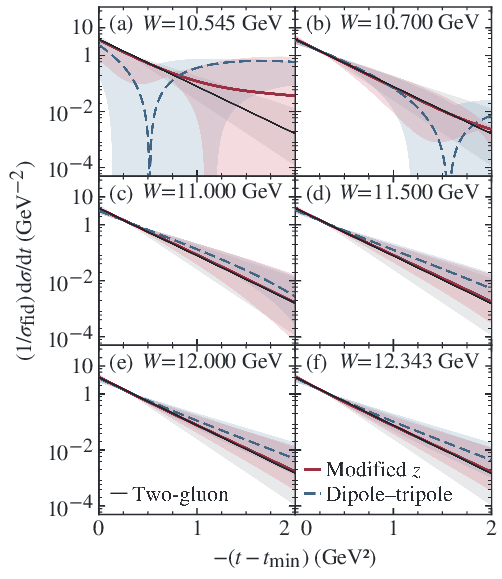}{forward}{Forward differential spectra for \(\gamma p\to\Ups p\), each normalized to its own fiducial cross section \(\sigma_{\rm fid}\) over \(0\leq -(t-t_{\min})\leq 2\gs\). Bands show the variation with \(b_*\) at fixed \(\kappa\).}}
\newcommand{\figGFF}{\wideplate{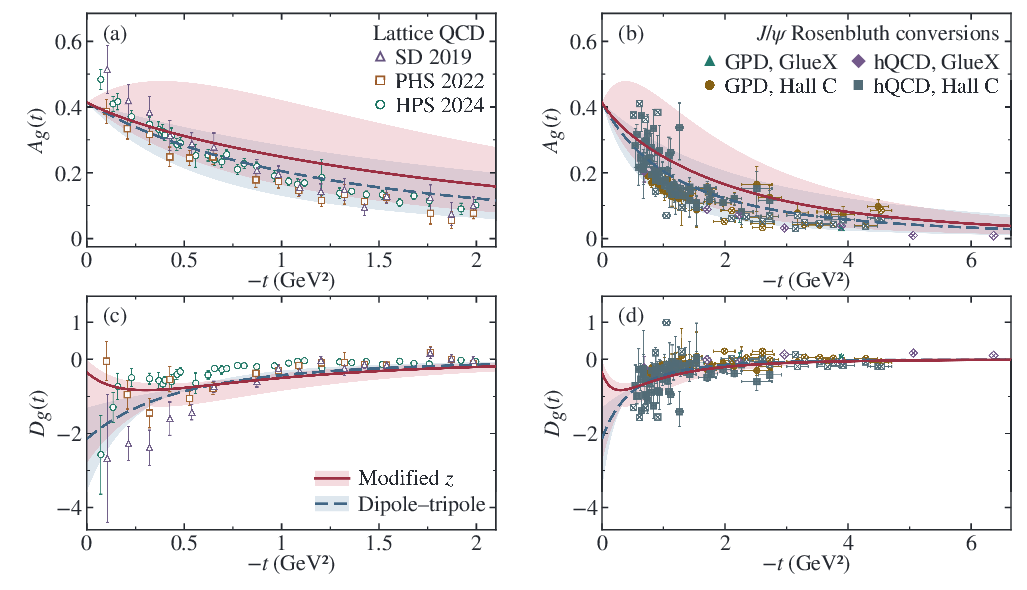}{gff}{Gluon gravitational form factors compared with finite-\(t\) lattice QCD results from SD~\cite{SD2019}, PHS~\cite{PHS2022}, and HPS~\cite{HPS2024} (left) and with two model conversions of Rosenbluth-type combinations extracted from \(J/\psi\) photoproduction~\cite{Pentchev2025} (right). Crosses superposed on symbols indicate central values without error bars. Shaded bands are defined as in Fig.~\ref{fig:forward}.}}
\newcommand{\figLF}{\wideplate{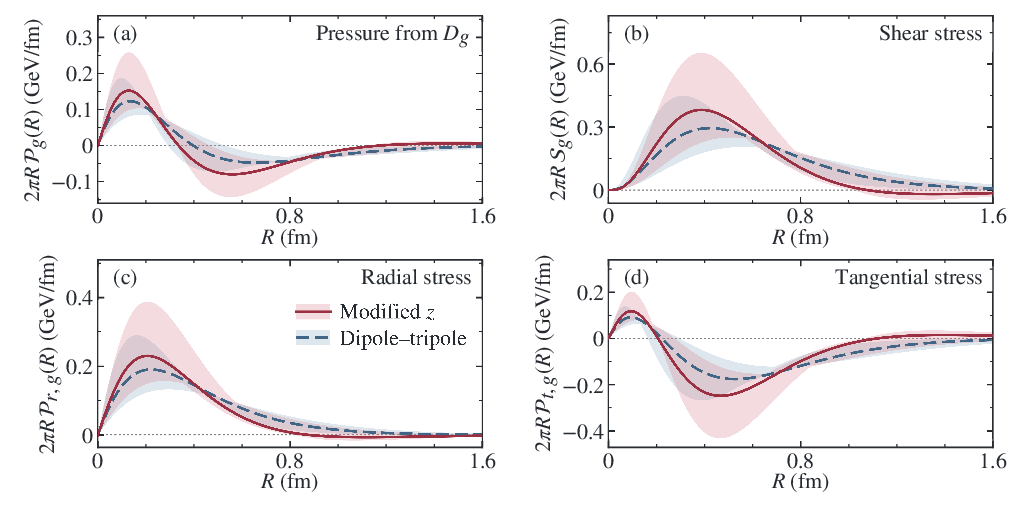}{lf}{Contributions of \(D_g\) to the transverse gluon (a) pressure, (b) shear stress, (c) radial stress, and (d) tangential stress, each weighted by \(2\pi R\). Bands follow Fig.~\ref{fig:forward}.}}
\begin{document}
\newcommand{\paperAbstract}{High-energy exclusive \(\Ups\) photoproduction is often viewed as a heavy-quark complement to \(J/\psi\) studies of the proton’s gluon gravitational form factors, but existing data lie far above threshold. In an effective two-gluon model, fits with large-\(x\) gluon exponents of 5 and 50 describe the collider data nearly equally well, yet their extrapolated cross sections differ by 52 orders of magnitude at a photon--proton energy of \(11\GeV\). We normalize the extrapolated spectra at zero momentum transfer, \(t=0\), and match them to a reduced gluon energy–momentum tensor (EMT) amplitude using a dipole--tripole form and a modified \(z\) expansion. At the lowest matching energy, the two solutions give distinct shapes near the physical forward boundary, including a dip in the central dipole--tripole solution whose position is sensitive to the matching weights and the extrapolated diffraction slope. Near-threshold \(\ud\sigma/\ud t\) measurements can test these shapes. At fixed gluon momentum form factor \(A_g(t)\), two EMT approximations give identical normalized spectra when the gluon \(D\)-term form factor \(D_g(t)\) is rescaled by a factor of four.}
\twocolumn[\startletter]
The gluon gravitational form factors (GFFs) \(A_g(t)\) and \(D_g(t)\) characterize complementary aspects of the proton’s energy–momentum tensor (EMT). \(A_g(0)\) gives the gluon momentum fraction, while \(D_g(t)\) enters the internal stress distribution~\cite{Ji1997,Polyakov2018,Lorce2019}. Exclusive heavy-quarkonium photoproduction provides access to these form factors because the heavy quark pair couples to the proton predominantly via gluon exchange~\cite{Ryskin1993}. Near-threshold \(J/\psi\) measurements from GlueX and Jefferson Lab Hall C~\cite{GlueX2019,GlueX2023,Duran2023} have made this probe practical, although the extracted form factors remain sensitive to the assumed production amplitude~\cite{Wang2023,Wang2024,GuoJiYuan2024}. Reaction dynamics also enter meson-beam studies~\cite{WangMesonBeams2025} of hidden-strange pentaquark candidates~\cite{WangHiddenStrange2025} and \(\Lambda\) resonances~\cite{GaoHyperon2026}, as well as the interpretation of BESIII \(\Lambda p\) and \(\bar{\Lambda}p\) elastic scattering data~\cite{WangBESIII2025}.

At a common renormalization scale and in the same scheme, bottomonium photoproduction probes the same proton matrix elements at a larger heavy-quark mass. For \(\Ups\), however, the lowest total-cross-section bin available for our fit begins at \(60\GeV\), well above the \(10.399\GeV\) production threshold~\cite{ZEUS2009}. Here we examine how much gluonic information these high-energy data actually fix and which near-threshold features future measurements could test.
\par
For \(\gamma p\to\Ups p\), let \(W\) be the photon–proton center-of-mass energy and \(u=-t\). In the effective two-gluon model~\cite{Zeng2020,WangUPC2026}, the differential cross section factorizes into a forward strength \(N(W)\) and an exponential in \(u\) with diffraction slope \(b(W)\),
\begin{equation}
\begin{aligned}
\frac{\ud\sigma}{\ud t}(W,-u)&=N(W)\,e^{-b(W)u},\\
N(W)&=K[a_0x^{a_1}(1-x)^{a_2}]^2,\\
b(W)&=b_*+\kappa\ln(W/W_*),
\end{aligned}\label{eq:xs}
\end{equation}
where \(x=M_\Upsilon^2/W^2\). Because only \(Ka_0^2\) enters the cross section, we fix \(K=50.68\,\mathrm{pb/GeV^2}\) and fit \(a_0\). Integrating over the two-body limits \([u_{\rm f},u_{\rm b}]\) gives \(\sigma=N\int_{u_{\rm f}}^{u_{\rm b}}e^{-bu}\,\ud u\), which vanishes at threshold where \(u_{\rm f}=u_{\rm b}\). Figure~\ref{fig:total} uses one H1 and two ZEUS cross sections~\cite{H12000,ZEUS2009} and three points digitized from the LHCb \(\gamma p\) extraction~\cite{LHCb2015}.
\figTotal

Two further measurements constrain the diffraction slope (Fig.~\ref{fig:constraints}). First, CMS measured the unresolved dimuon spectrum \(\sum_{n=1}^3\mathcal B_{n\to\mu\mu}\,\ud\sigma_n/\ud p_{\mathrm T}^2\) in four \(p_{\mathrm T}^2\) bins for \(|y|<2.2\) in ultraperipheral \(p\)Pb collisions, where \(\sigma_n\) denotes exclusive \(\Upsilon(n\mathrm S)\) production and \(\mathcal B_{n\to\mu\mu}\) its dimuon branching fraction~\cite{CMS2019}. Taking \(p_{\mathrm T}^2\simeq u\), we sum the three states with photon-flux, branching-ratio, and feed-down weights under a common slope and energy dependence~\cite{CMS2019,STARlight}, floating the overall CMS normalization so that only the relative bin heights constrain the shape. The CMS \(\gamma p\) cross sections in Fig.~\ref{fig:total} share these events and serve only as a cross-check.
\figSlope
Second, ZEUS measured the \(\Ups\) diffraction slope directly over \(60<W<220\GeV\)~\cite{ZEUS2012}. We set \(W_*=\sqrt{60\times220}\GeV\) and adopt \(\kappa=0.46\gi\) from \(J/\psi\) photoproduction~\cite{Zeng2020,ZEUS2002}. Minimizing the inverse-variance-weighted sum of squared residuals \(Q\) gives the reference fit in Table~\ref{tab:central}, with \(b_*=4.98\gi\).

Because the six \(\gamma p\) bins probe \(x\lesssim0.01\) at their centers, compared with \(x\simeq0.6\)–0.8 in the near-threshold matching window, they have almost no leverage on the large-\(x\) exponent \(a_2\). Fixing \(a_2\) to 5 or 50 and refitting raises \(Q\) by less than 0.3 in either case, yet the two extrapolations differ by 52 orders of magnitude at \(W=11\GeV\). At \(W=12\GeV\), the reference cross section also lies about 19 orders of magnitude below the instanton-liquid prediction in Fig.~6(d) of Ref.~\cite{LiuZahed2024}. With the absolute rate so poorly constrained, we turn to the momentum-transfer dependence.
\par
Near threshold, the physical forward boundary shifts rapidly with energy. We take the incident proton along \(+z\) in the \(\gamma p\) center-of-mass frame and use \(v^+=(v^0+v^z)/\sqrt{2}\), so that \(p_\gamma^+=0\). The skewness for a meson of mass \(M_V\) is~\cite{GuoJiLiu2021,TanLu2026a}
\begin{equation}
 \xi=\frac{M_V^2-t}{2(W^2-M_p^2)-M_V^2+t}.
 \label{eq:sk}
\end{equation}
\figSkew
\figForward
Going from \(J/\psi\) to \(\Ups\) raises the threshold skewness but also moves the forward boundary farther from \(t=0\) (Fig.~\ref{fig:skew}). Across our bottomonium matching window, the forward \(\xi\) falls from 0.74 to 0.42, so a large threshold skewness alone does not ensure lowest-moment dominance throughout~\cite{GuoJiYuan2024}.

To connect the transfer falloff with proton structure, we adopt the reduced gluon EMT amplitude used in charmonium photoproduction~\cite{Wang2023,Wang2024}, which omits the explicit skewness dependence present in descriptions based on gluon generalized parton distributions (GPDs)~\cite{GuoJiYuan2024,GuoJiLiu2021}. In the trace approximation for \(\bar C_g\), neglecting \(+3t(B_g+D_g)/(16M_p)\) gives \(G_g(t)\simeq 3M_p A_g(t)/4-tD_g(t)/(4M_p)\).

Normalizing both spectra at \(t=0\) cancels the poorly constrained near-threshold production strength \(N(W)\), allowing us to compare the two-gluon shape \(e^{-b(W)u}\) with \(|F(u)|^2\), where
\begin{equation}
 F(u)=\frac{G_g(-u)}{G_g(0)}=\frac{A_g(-u)+uD_g(-u)/(3M_p^2)}{A_g(0)}.
 \label{eq:match}
\end{equation}
Alternatively, retaining the \(B_g+D_g\) term in the same trace approximation and setting \(B_g=0\) changes the coefficient of \(uD_g(-u)\) in the numerator to \(1/(12M_p^2)\). Shanahan and Detmold found \(B_g(t)\) consistent with zero over their sampled range~\cite{SD2019}. Guo et al. also neglected it in near-threshold \(J/\psi\) photoproduction~\cite{GuoYuanZhao2025}. At fixed \(A_g\), rescaling \(D_g(t)\) by a factor of four then restores the same \(F(u)\) at every \(u\), while multiplying the \(D_g\) contributions to transverse pressure and shear by four.

\nocite{CT18,StrakovskyEIC,PHS2022,SD2019}
\figGFF
At the lowest matching energy, the forward boundary \(u_{\rm f}\simeq4.2\gs\) lies far from \(u=0\). We fix \(A_g(0)=0.414\) to the CT18 gluon momentum fraction at \(\mu=2\GeV\) in the \(\overline{\rm MS}\) scheme~\cite{CT18}, without evolving the form factors to the bottomonium scale. Guided by the projected momenta in Fig.~4 of Ref.~\cite{StrakovskyEIC}, we match over \(10.545\le W\le12.343\GeV\). We do not fit the projected cross sections. Across this range \(b(W)\) rises only from \(3.88\) to \(3.96\gi\), so the physical intervals shift while the exponential slopes change little. We fit a common \(|F(u)|^2\), weighting equally the mean squared logarithmic residuals for the local spectrum (the first \(1\gs\) above \(u_{\rm f}\)) and for the integral over \([u_{\rm f},u_{\rm b}]\). We average uniformly in \(W\) and, for the local spectrum, in \(u\). Both targets derive from the same extrapolation.

We compare two parametrizations (Table~\ref{tab:central}). For the dipole--tripole form \(X(t)=X(0)/(1-t/m_X^2)^{n_X}\), we set \(n_A=2\), \(n_D=3\) and fit \(m_A,m_D,D_g(0)\) with \(D_g(0)<0\) and no sign constraint on \(F\). We also use the modified \(z\) expansion~\cite{PHS2022},
\begin{equation}
 \begin{aligned}
 X(t)&=\frac{\sum_{n=0}^{2}c_{Xn}z(t)^n}{(1-t/\Lambda_X^2)^3},\\
 z(t)&=\frac{\sqrt{t_c-t}-\sqrt{t_c-t_0}}{\sqrt{t_c-t}+\sqrt{t_c-t_0}},
 \end{aligned}
 \label{eq:z}
\end{equation}
where \(X=A_g,D_g\) and \(t_0=t_c[1-\sqrt{1+4\gs/t_c}]\). We use the tripole masses \((\Lambda_A,\Lambda_D)=(1.641,1.070)\,\mathrm{GeV}\) and lattice branch point \(t_c=4(0.450\GeV)^2\) of Pefkou, Hackett, and Shanahan (PHS)~\cite{PHS2022}. With \(A_g(0)\) fixed, we fit five coefficients by bounded least squares with \(D_g(0)\le0\). From 24 starts we retain the lowest-residual solution found with \(F>0\) throughout the local window. The heavy lattice pion mass limits the interpretation of forward slopes and long-distance densities.

\begin{table}[!tb]
\centering
\captionsetup{position=top}
\caption{Central parameters of the reaction fit and GFF matches. Extra digits are retained to reproduce the central curves and do not indicate statistical precision. The high-energy data constrain \(a_2\) only weakly. Given \(c_{A1}\) and \(c_{A2}\), \(A_g(0)=0.414\) fixes \(c_{A0}\).}\label{tab:central}
\begingroup
\fontsize{8.6}{10.5}\selectfont
\setlength{\tabcolsep}{1.5pt}
\begin{tabular*}{\columnwidth}{@{}l@{\extracolsep{\fill}}lr@{}}
\toprule
Model & Parameters & Central values \\
\midrule
Two-gluon & \(a_0,\,a_1,\,a_2\) & \(2.0550,\ {-0.18717},\ 23.390\) \\
 & \(b_*\;(\mathrm{GeV}^{-2})\) & \(4.9835\) \\
\addlinespace[2pt]
Dipole--tripole & \(m_A,\,m_D\;(\mathrm{GeV})\) & \(1.54183,\ 1.18569\) \\
 & \(D_g(0)\) & \({-2.15007}\) \\
\addlinespace[2pt]
Modified \(z\) & \(c_{A0},\,c_{A1},\,c_{A2}\) & \(0.68152,\ 1.89617,\ 3.08127\) \\
 & \(c_{D0},\,c_{D1},\,c_{D2}\) & \({-3.53717},\ {-10.25624},\ 19.50848\) \\
\bottomrule
\end{tabular*}
\endgroup
\end{table}
\par

To compare forward shapes across energies, we follow GlueX~\cite{GlueX2019} in measuring momentum transfer from the physical forward endpoint \(t_{\min}=-u_{\rm f}\). We divide each curve in Fig.~\ref{fig:forward} by its fiducial cross section over the first \(2\gs\),
\begin{equation}
\sigma_{\rm fid}(W)=
\int_{t_{\min}-2\gs}^{t_{\min}}
\frac{\ud\sigma}{\ud t}(W,t)\,\ud t .
\label{eq:fid}
\end{equation}
This convention is for display only, while the matching retains the \(t=0\) reference. Even at the level of the extrapolated input, model differences appear. At \(W=11.5\GeV\), our two-gluon spectrum falls more steeply near \(t_{\min}\) than the GPD prediction in Fig.~9 of Ref.~\cite{GuoJiLiu2021}. Between our two matched forms, the contrast is sharpest at \(W=10.545\GeV\) [Fig.~\ref{fig:forward}(a)], where the \(A_g\) and \(D_g\) terms in the central dipole--tripole amplitude cancel about \(0.5\gs\) beyond the forward endpoint. Because this zero sits at fixed \(u\), it moves outside Fig.~\ref{fig:forward} by \(W=11\GeV\) as \(u_{\rm f}\) decreases. Although the selected modified \(z\) solution follows the exponential falloff more closely, it has two extra parameters and the imposed \(F>0\) condition excludes a zero in the local window. The dip is a feature of this central solution, and the comparison does not establish a preference between the two parametrizations.

The dip position is also sensitive to the fit setup. At \(W=10.545\GeV\), raising the local-spectrum weight from \(1/2\) to \(3/4\) places the first dipole--tripole zero more than \(1\gs\) away from the forward endpoint. Varying \(b_*\) alone within its \(\Delta Q\le1\) profile interval can also do so. Throughout Figs.~\ref{fig:forward}--\ref{fig:lf}, the shaded bands reflect only this variation of \(b_*\) at fixed \(\kappa\), with the matching weights, slope law, and EMT approximation held fixed. Beyond the dip, the rebounding tail enhances the integrated cross section. Under the common \(t=0\) normalization, integrating over the full physical interval at \(10.545\GeV\) gives about 8.5 times the two-gluon value for dipole--tripole and 1.1 times for modified \(z\). Even this agreement, however, hinges on the assumed slope evolution. A constant slope (\(\kappa=0\)) describes the collider data nearly as well, but rematching the modified \(z\) form raises its lowest-energy full-range integral ratio from 1.1 to about 12.
\par
Equation~\eqref{eq:match} shows why even an exactly known spectrum cannot separate the two form factors. Any smooth shift \(\delta D_g(-u)\) can be offset by \(\delta A_g(-u)=-u\,\delta D_g(-u)/(3M_p^2)\) without altering \(F(u)\).

Figure~\ref{fig:gff} compares our two solutions with finite-\(t\) lattice QCD calculations (left panels) from Shanahan and Detmold (SD)~\cite{SD2019}, PHS~\cite{PHS2022}, and Hackett, Pefkou, and Shanahan (HPS)~\cite{HPS2024}, as well as with two model conversions of Rosenbluth-type combinations from \(J/\psi\) photoproduction (right panels)~\cite{Pentchev2025}. SD and PHS share a gauge ensemble (with PHS supplying our pole scales), and all lattice results are independent of our amplitude truncation. The difference between the two fits is largest in \(D_g\) at small \(|t|\). Dipole--tripole gives \(D_g(0)\simeq-2.15\), close to the central value of the \(z\) extrapolation by HPS~\cite{HPS2024}, whereas modified \(z\) gives \(-0.35\). At \(-t\simeq1.04\gs\), however, both central fits yield a more negative \(D_g\) than the HPS lattice point.

\figLF

Varying the matching window exposes the same instability. Raising its lower end to \(11\GeV\) drives \(D_g(0)\) in the modified \(z\) fit to its upper bound of zero, even though the full integral at \(11\GeV\) still agrees with the two-gluon value within 3\%.

As the right panels of Fig.~\ref{fig:gff} illustrate, \(J/\psi\) photoproduction faces a related ambiguity. Converting the same Rosenbluth-type combinations using either the lowest gluon GPD moment or a holographic amplitude leads to appreciably different \(D_g\) values even with \(B_g\) neglected in both cases.

This model dependence propagates directly into derived spatial quantities. In the CLAS12 convention~\cite{Chatagnon2026}, the gluon mass and scalar radii depend on both \(A'_g(0)\) and \(D_g(0)\), but even at the highest matching energy the physical region stops about \(0.77\gs\) short of \(t=0\). Extrapolating across this gap yields negative mean-square radii for some modified \(z\) solutions, precluding a reliable radius determination.

A similar spread appears in the transverse stresses (Fig.~\ref{fig:lf}). Let \(\widetilde D_g(R)\) denote the two-dimensional Fourier transform of \(D_g(-\boldsymbol{\Delta}_\perp^2)\) at zero skewness~\cite{Lorce2019,Burkardt2000,Freese2021}. Following Tan and Lu~\cite{TanLu2026b}, we rescale the light-front stresses by \(P^+/(2M_p)\), where \(P^+\) is the proton plus momentum. The \(D_g\) contributions to pressure and shear are
\begin{equation}
\mathcal P_g=\frac{\widetilde D_g''+\widetilde D_g'/R}{16M_p},\qquad
\mathcal S_g=-\frac{\widetilde D_g''-\widetilde D_g'/R}{8M_p},
\label{eq:stress}
\end{equation}
where primes denote \(R\) derivatives and the radial and tangential stresses are \(\mathcal P_g\pm\mathcal S_g/2\). (The full gluon pressure also requires \(\bar C_g\).) The two fits produce noticeably different magnitudes and radial dependences for these profiles, and at \(R=1.4\fm\), rematching with a constant slope (\(\kappa=0\)) even reverses the sign of the modified \(z\) pressure contribution.
\par
In summary, existing high-energy \(\Ups\) photoproduction data constrain the production rate and diffraction slope in the collider regime, but leave the near-threshold cross section largely undetermined. The normalized shape remains sensitive to the slope evolution, and separating \(A_g\) from \(D_g\) requires an independent constraint. At fixed \(A_g\), the two EMT approximations considered here admit the same normalized spectrum with a fourfold difference in \(D_g(t)\) and hence in its contributions to transverse pressure and shear.

Prospects for near-threshold \(\Ups\) photoproduction at the US Electron--Ion Collider and the proposed Electron--Ion Collider in China~\cite{EICWhite,EICYellow,EicCWhite} have been explored in feasibility studies~\cite{StrakovskyEIC,GryniukEIC,XuEicCY2020,ATHENAUpsilon2022}. Our results motivate measurements of the absolute \(\gamma p\to\Ups p\) total cross section over \(W\simeq10.5\text{--}12.3\GeV\) and of the forward \(t\) distribution near the lower end to test the spectral shape without extrapolating to \(t=0\).
\par
\par\Needspace{4\baselineskip}\addvspace{.8\baselineskip}
\noindent\textbf{Acknowledgments}\par\nobreak\vspace{2pt}
\indent This work is supported by the National Natural Science Foundation of China under Grant Nos.~12565018, 12247101, and 12065014 and by the Natural Science Foundation of Gansu Province under Grant No.~22JR5RA266.\par

\end{document}